%% file: main.tex
\RequirePackage[T1]{fontenc}
\documentclass[conference,10pt]{IEEEtran}
\usepackage{cite}
\usepackage{amsmath,amssymb}
\usepackage{graphicx}
\usepackage{booktabs}
\usepackage{stfloats}
\usepackage[hidelinks]{hyperref}
\hypersetup{pdftitle={Improving Speech Recognition with Deep Cross-Layer Attention and Encoder Looping},
            pdfauthor={Amit Kumar Singh Yadav, Kratika Bhagtani, Robert Xu}}

\begin{document}
\title{Improving Speech Recognition with Deep Cross-Layer Attention and Encoder Looping}
\author{
\IEEEauthorblockN{Amit Kumar Singh Yadav$^{1}$ \quad Kratika Bhagtani$^{2}$ \quad Yu Chen (Robert) Xu$^{1}$}
\IEEEauthorblockA{$^{1}$Ishiki Labs Inc. \qquad $^{2}$Purdue University\\
% }
Correspondence: \href{mailto:founders@ishikilabs.ai}{founders@ishikilabs.ai}}
}
\maketitle

\begin{abstract}

% In Whisper Turbo and Parakeet, transcript characters are easier to predict from the last block than from the first. However,
In Transformer- and Conformer-based speech recognition models, each encoder block processes the output of the preceding block.
When a speaker is far from the
microphone, or speaking in a noisy environment, subtle acoustic features are important for recognizing the speech.
We show that these frame-level acoustic features
% describing how energy varies across time and frequency
are, on average, harder to predict from the last encoder block than from the first.
To address this, we propose \textbf{Deep Cross-Layer Attention (DCA)} to give later blocks access to speech features from earlier blocks.
We also introduce \textbf{Looping} to repeat the last few encoder blocks when the model is uncertain about its predictions.
We apply our method to eight open-source speech recognition models: Whisper-v3-Turbo, Distil-Whisper-3.5, Parakeet-TDT-0.6B, Qwen3-ASR-0.6B, Cohere-Transcribe-2.0, Musci-Qwen-2B, TheStageAI's Whisper-Turbo and Oruk-Fourier-2B.
We evaluate these models on ten public test sets from the Hugging Face OpenASR benchmark.
On the seven standard test sets, our selected configurations reduce the average word error rate (WER) by 0.14 to 2.66 percentage points for six of the eight models.
On far-field speech from Treble10 with added background noise at a signal-to-noise ratio of 5\,dB, WER decreases for all eight models, with an average reduction of 2.72 percentage points.
We release the code, checkpoints and data to reproduce all the experiments   \href{https://github.com/aksy1999/speech-dca-loop/}{\underline{here}}.

\end{abstract}


\section{Introduction}
\label{sec:intro}
Consider the two sentences ``Please take a seat'' and ``Please take a sheet.''
Both sentences are meaningful.
To determine which word the speaker used, we need to distinguish the sounds \emph{s} and \emph{sh}.
These sounds differ in how their energy is distributed across frequencies.
When a speaker is far from the microphone, reflections of the speech signal from the walls of a room and background noise can make this distinction difficult.

\begin{figure*}[t]
\centering
\includegraphics[width=.97\textwidth]{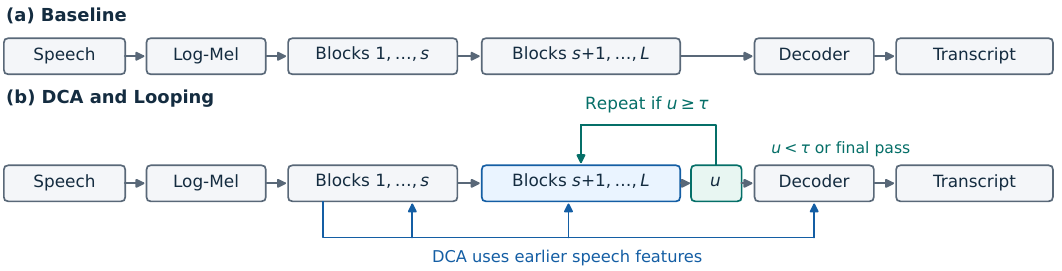}
\caption{Block diagram of (a) an existing ASR model and (b) the proposed method. Blocks $1,\ldots,s$ process the speech features once. The decision to repeat blocks $s+1,\ldots,L$ depends on the uncertainty $u$ of the first pass and a threshold $\tau$. Both paths use the same decoder.}
\label{fig:arch}
\end{figure*}

In automatic speech recognition (ASR), a speech signal is divided into short overlapping segments referred to as frames.
For each frame, we obtain features that describe the energy of the signal in different frequency bands.
An encoder processes these features, and a decoder uses the output of the encoder to generate the transcript.
Several existing ASR methods use a Transformer or a Conformer as the encoder~\cite{radford2023whisper,gulati2020conformer,rekesh2023fastconformer,yadav2025speechnllama,cohere2026transcribe,gandhi2023distilwhisper,yadav2026audiowsp}.
As shown in Fig.~\ref{fig:arch}(a), the output of one encoder block is the input to the next block.
Hence, the decoder receives the output of the last block even though the features that distinguish two sounds may be easier to obtain from an earlier block.

\begin{figure}[!t]
\centering
\includegraphics[width=\columnwidth]{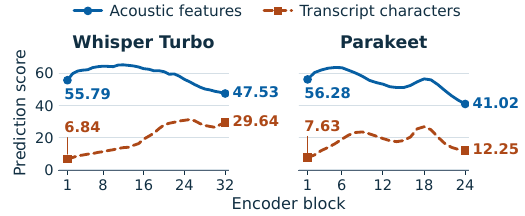}
\caption{Acoustic and character scores before adaptation on Treble10 at 5\,dB.}
\label{fig:first-last}
\end{figure}

Can we estimate the difference in energy between the higher and lower frequency bands of a frame from the output of an encoder block?
For Whisper Turbo~\cite{radford2023whisper} and Parakeet~\cite{sekoyan2025parakeet}, a linear predictor estimates acoustic features such as this one more accurately, on average, from the first block than from the last (Fig.~\ref{fig:first-last}).
We observe the opposite trend for transcript characters.

In this work, we make two modifications to an existing ASR model, as shown in Fig.~\ref{fig:arch}(b).
First, we propose Deep Cross-Layer Attention (DCA) for speech recognition.
For each frame, DCA learns how much to use the features from earlier blocks while processing that frame in a later block.
Second, we use the predictions from the first pass to decide whether to repeat the last few encoder blocks and how to modify their input.
We call this procedure Looping. When we repeat the blocks, we combine the speech features from both passes before generating the transcript.
% We examine whether adaptation makes acoustic features easier to predict without making characters harder to predict.
We compare recognition errors with those of the original models and models fine-tuned without DCA or Looping.

We review related work in Sec.~\ref{sec:related} and describe our method in Sec.~\ref{sec:method}. Sections~\ref{sec:setup} and~\ref{sec:results} present the experiments and results. We conclude in Sec.~\ref{sec:conclusion}.

\section{Related Work}
\label{sec:related}
Belinkov et al.~\cite{belinkov19_interspeech} and Pasad et al.~\cite{pasad2021layer,pasad2023comparative} examined how acoustic and linguistic information varies across the layers of speech encoders.
Recognition accuracy alone does not tell us which acoustic details the encoder retains.
For example, Salvi et al.~\cite{salvi2024comparative} found that lower recognition error did not always make synthetic speech easier to detect from the encoder output.
Xiao and Vu~\cite{xiao25d_interspeech} improved detection by combining decisions from several layers.

Shih and Harwath~\cite{shih2024interface} combined speech encoder layers using weighted sums or convolutions.
Hojo et al.~\cite{hojo2024boosting} used attention to combine lower and upper layers separately when computing the ASR training loss.
In language models trained on text, combining earlier layer outputs improves next-token prediction~\cite{pagliardini2024denseformer,zhu2025hyperconnections,heddes2025dca}.
DenseFormer~\cite{pagliardini2024denseformer} learns weights for earlier Transformer layers, whereas DeepCrossAttention~\cite{heddes2025dca} also conditions these weights on the input.
For speech, our method uses changes across both encoder blocks and neighboring frames.

Several ASR methods use the transcript predicted in one pass to improve recognition in the next.
In a deliberation model, a second decoder uses both the speech features and the candidate transcripts from the first pass~\cite{hu2020deliberation,mavandadi21_interspeech,hu22_interspeech}.
Another approach is to give a language model several candidate transcripts and ask it to correct the recognition errors~\cite{chen2023hyporadise,ma23e_interspeech}.
Speech-N-LlaMA~\cite{yadav2025speechnllama} uses the predicted transcript as part of the input to the next pass during training, but uses a single pass during inference.
Beyond transcription, language models can use environmental sounds to decide when to alert a listener~\cite{yadav26b_interspeech} or conversation transcripts to decide whether to respond~\cite{bhagtani26_interspeech}.

Speech features can also be refined before generating a transcript.
Nozaki and Komatsu~\cite{nozaki2021conditioning} add intermediate predictions to the input of the next encoder layer.
Universal Transformers~\cite{dehghani2019universal} and looped Transformers~\cite{giannou2023looped} reuse the same weights across repetitions.
In ASR, Komatsu~\cite{komatsu2022folded} and Kusunoki et al.~\cite{kusunoki24_interspeech} use intermediate predictions to refine speech features by repeating encoder blocks.
More recently, Kaloga et al.~\cite{kaloga2026larm} showed that increasing the number of passes through shared encoder blocks can reduce recognition errors.
In our work, we use the uncertainty of the first pass to decide whether to repeat the last few blocks of a pretrained encoder.
We retain the output of the first pass and combine it with the updated features when we repeat these blocks.

\section{Proposed Method}
\label{sec:method}
We first describe the baseline model and then explain how we modify its inputs using DCA and Looping during training and inference.
\subsection{Baseline ASR Model}
We convert the speech signal to a log-Mel spectrogram, i.e., the logarithm of the energy in each Mel frequency band as a function of time~\cite{davis1980comparison,radford2023whisper}.
The initial layers of the ASR model reduce the number of frames and provide a sequence of feature vectors.
We denote this sequence by $H^{(0)}\in\mathbb{R}^{T\times D}$, where $T$ is the number of frames after this reduction and $D$ is the dimension of each feature vector.
Let $F_\ell$ denote the $\ell$th block of an encoder with $L$ blocks.
The output of block $\ell$ is
\begin{equation}
 H^{(\ell)}=F_\ell(H^{(\ell-1)}),\qquad \ell=1,\ldots,L.
\end{equation}
We refer to processing the input once through blocks $1,\ldots,L$ as the first pass.
The baseline model uses $H^{(L)}$ to predict the sequence of tokens in the transcript. A token can be a word or part of a word.

\begin{figure*}[t]
\centering
\includegraphics[width=.98\textwidth]{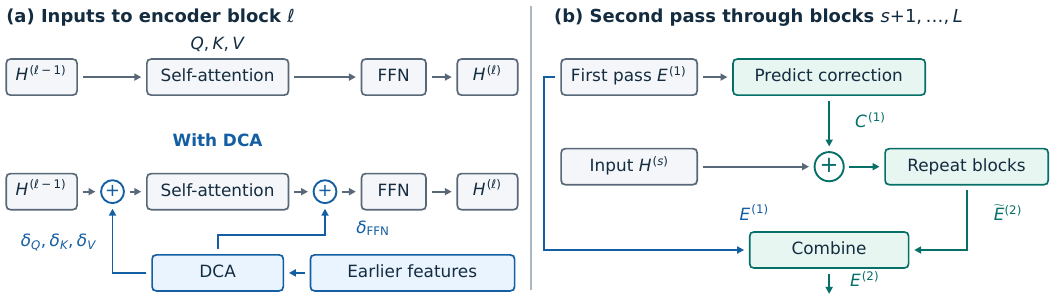}
\caption{(a) An encoder block with and without DCA. (b) A second pass through the last $L-s$ blocks.}
\label{fig:zoom}
\end{figure*}

\subsection{Deep Cross-Layer Attention}
\label{sec:dca}
We first describe how we obtain the inputs to DCA. Consider block 6 of an encoder.
The input to this block is $H^{(5)}$.
We can express this input as the sum of four terms:
\begin{align}
 H^{(5)}={}&H^{(0)}+(H^{(3)}-H^{(0)})\nonumber\\
 &+(H^{(4)}-H^{(3)})+(H^{(5)}-H^{(4)}).
\label{eq:increments}
\end{align}
The first term represents the initial speech features. The second term represents the change in these features after the first three blocks. The remaining two terms represent the changes made by blocks 4 and 5, respectively.
Adding the four terms with equal weights gives us the original input to block 6. Using different weights allows us to vary the contribution of each term.
For example, two frames can have the same sum even if their earlier features differ. DCA can use this difference to distinguish sounds such as \emph{s} and \emph{sh}.
We use a similar decomposition for the other blocks. For blocks with fewer than three preceding blocks, we use the available terms.

Next, we consider changes in speech features across time.
Let $h_t$ denote the input to the current block at frame $t$.
We use two additional features, $(h_{t+1}-h_{t-1})/2$ and $h_{t+1}-2h_t+h_{t-1}$, which describe the change in the features and the change in their slope, respectively.
To include frames farther apart, we also use one-dimensional filters with five coefficients spaced 1, 3 and 9 frames apart.
We learn the filters separately for each feature dimension.
For example, for a frame spacing of 20\,ms, the time between the first and last frames of these filters is 80, 240 and 720\,ms, respectively.

We now describe where we use these features.
In self-attention, the representation of a frame, referred to as the query ($Q$), is compared with the keys ($K$) of the frames in the utterance.
The resulting weights are used to combine their values ($V$).
This operation is performed in parallel on smaller groups of features, referred to as attention heads.
As shown in Fig.~\ref{fig:zoom}(a), we learn a separate update for the input to each of the query, key, value and feed-forward network (FFN) projections.
For example, the query in a Transformer block is obtained as
\begin{equation}
 Q=\mathrm{LN}(H^{(\ell-1)}+\delta_Q)W_Q ,
\end{equation}
where $\mathrm{LN}$ denotes layer normalization, $W_Q$ is the query projection matrix and $\delta_Q$ is the update obtained using DCA.
We use $\delta_K$ and $\delta_V$ similarly. We add $\delta_{\mathrm{FFN}}$ to the input of the FFN after self-attention.

\begin{figure*}[t]
\centering
\includegraphics[width=.98\textwidth]{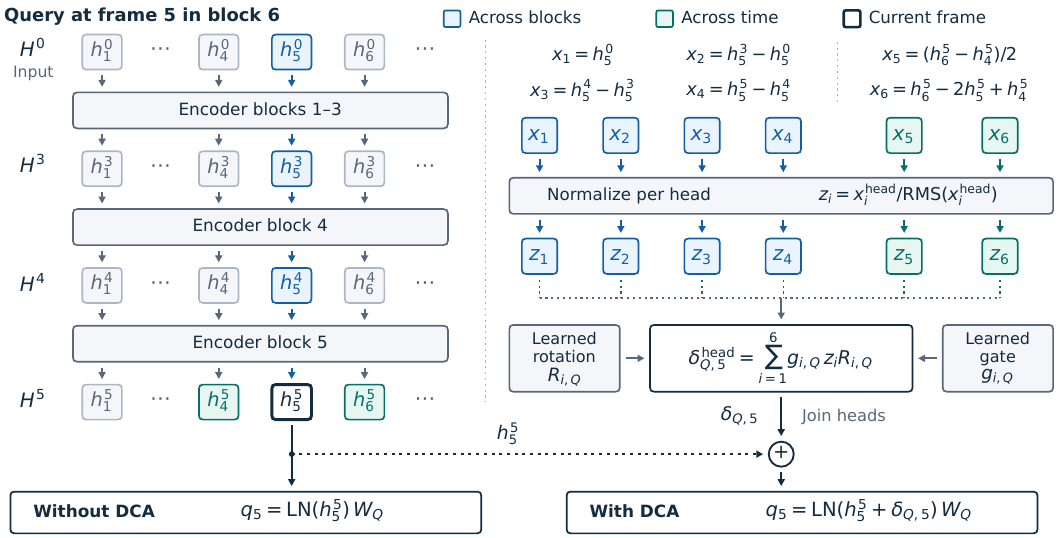}
\caption{Computing the query with and without DCA. The update uses features from earlier blocks and neighboring frames.}
\label{fig:query}
\end{figure*}

In Fig.~\ref{fig:query}, each small box on the left represents a frame vector $h_t^{(\ell)}$, row $t$ of $H^{(\ell)}$.
For frame 5, $x_1,\ldots,x_4$ are the four terms in~\eqref{eq:increments} and $x_5,x_6$ are the two changes across frames 4, 5 and 6.
We split each $D$-dimensional vector $x_i$ across heads and divide each head's portion $x_i^{\mathrm{head}}$ by its root mean square to obtain $z_i$.
Let $m$ be the number of such vectors. For each projection $b$, we obtain the update
\begin{equation}
 \delta_b=\sum_{i=1}^{m}g_{i,b}\,z_iR_{i,b}.
\label{eq:dca}
\end{equation}
For $b=Q$, we concatenate the updates from all heads to obtain row $t$ of $\delta_Q$.
To compute $q_5$, the fifth row of $Q$, we add $\delta_{Q,5}$ to $h_5^{(5)}$ before layer normalization and projection by $W_Q$.
The scalar weight $g_{i,b}$ depends on the source vector, the current block input and, when available, statistics of the utterance such as its energy distribution.
We use a separate matrix $R_{i,b}$ to allow the same feature to contribute in different directions to different projections.
To change the direction of a vector without changing its length, we use an orthogonal matrix.
For a learned square matrix $M$, we obtain $R$ using the Cayley transform~\cite{helfrich2018cayley},
\begin{equation}
 A=(M-M^\top)/2,\qquad R=(I+A)^{-1}(I-A),
\end{equation}
where $I$ is the identity matrix. Since $A^\top=-A$ and the factors $I+A$ and $I-A$ commute, $R^\top R=I$. Thus, $R$ preserves the length of $z_i$, and $g_{i,b}$ determines the magnitude and sign of its contribution.

\subsection{Looping}
\label{sec:loop}
We divide the encoder into two parts at block $s$.
We retain the output $H^{(s)}$ of the first part. Let $E^{(1)}$ denote the speech representation obtained after the first pass.
Repeating blocks $s+1,\ldots,L$ with the same input and the same weights would give us the same output at inference.
We therefore use the predictions from the first pass to modify $H^{(s)}$ before repeating these blocks.

\subsubsection{Deciding when to repeat the blocks}
We train an auxiliary classifier using connectionist temporal classification (CTC)~\cite{graves2006ctc}.
For each frame, the classifier provides a probability for each token and a blank symbol. The blank allows the classifier to skip a frame without predicting a token.
Unlike the decoder, this classifier uses a reduced English vocabulary of 4,096 entries for Whisper and Qwen3.
We omit tokens outside this vocabulary from the auxiliary targets and use an unknown symbol if none remain.
Consequently, the classifier need not distinguish all the words that the decoder has to recognize.

Let $p_t$ be the probability of the blank at frame $t$. We take the 16 most probable nonblank tokens and normalize their probabilities to sum to one. We denote these probabilities by $q_{t,j}$.
In the Whisper, Parakeet and Qwen3 encoders, we measure uncertainty as
\begin{align}
 a_t &= -\frac{1}{\log 16}\sum_{j=1}^{16}q_{t,j}\log q_{t,j},\\
 u_t &= \min\{1,(1-p_t)(a_t+p_t/2)\}.
\end{align}
Here $a_t$ is the normalized entropy. The factor $1-p_t$ gives less weight to frames that are likely to be blank.
We sort the scores of the valid frames in decreasing order and use the score at rank $1+\lfloor 0.1T_{\rm valid}\rfloor$ as the utterance uncertainty $u$, where $T_{\rm valid}$ excludes padding.
For Cohere, we use an average of the frame uncertainties weighted by the probability of speech.
When $u<\tau$, we use $E^{(1)}$ for decoding. Otherwise, we repeat the upper part of the encoder.

\subsubsection{Input and output of the next pass}
For each frame, we compute a weighted sum of token embeddings using the nonblank token probabilities. A token embedding is a vector representing a token.
We project this sum to the dimension of the speech features and compare it with the current encoder output.
A small neural network uses the two representations, their difference and the uncertainty scores to predict a correction $C^{(k-1)}$ for pass $k$.
We process $H^{(s)}+C^{(k-1)}$ through blocks $s+1,\ldots,L$ to obtain a new representation $\widetilde E^{(k)}$.
The blocks share their pretrained weights across passes.

One uncertain word can trigger a second pass through the entire utterance. Replacing all the features may then change words that the model recognized correctly.
Inspired by Halpern's iteration~\cite{halpern1967fixed}, we keep the first pass as a reference for each subsequent pass, as shown in Fig.~\ref{fig:zoom}(b).
In the Transformer implementation, we obtain
\begin{align}
 B^{(k)} &=(1-\lambda_k)E^{(1)}+\lambda_k\widetilde E^{(k)},\\
 E^{(k)} &= B^{(k)}+\eta_k\big[D_t E^{(1)}-D_t\widetilde E^{(k)}\big].
\label{eq:blend}
\end{align}
Here $0<\lambda_k<1$ and $\eta_k$ are learned weights, and $D_t$ denotes the first difference across neighboring frames defined in Sec.~\ref{sec:dca}.
The second term in~\eqref{eq:blend} lets the model adjust how rapidly the features change across frames.
We refer to this combination with the first pass as \emph{anchored looping}. In the Cohere implementation, the correction uses consecutive-frame differences of the first pass and the blended output.

\subsection{Training and Inference}
We use low-rank adaptation (LoRA)~\cite{hu2022lora} to fine-tune the pretrained projections.
For a weight matrix $W$, LoRA learns two smaller matrices whose product is added to $W$. We use additional pass-specific weights in the repeated blocks.
During multi-pass training, we apply the recognition loss to the output of each pass.
For $K>1$ passes, we assign a weight of $1/4$ to the first pass and distribute the remaining $3/4$ equally among the subsequent passes.
For each subsequent pass, we also penalize an increase in recognition loss over the preceding pass. For losses $\ell_{k-1}$ and $\ell_k$ on the same prediction, the penalty is
\begin{equation}
 \tfrac{1}{2}\max\{0,\ell_k-\mathrm{stopgrad}(\ell_{k-1})\}.
\end{equation}
The operation $\mathrm{stopgrad}$ keeps the previous loss fixed when computing the gradient of this penalty.
We use token cross-entropy for the encoder-decoder models and the transducer loss for Parakeet.
The auxiliary CTC loss trains the frame classifier. For training with noisy speech, we also use the similarity between the representations of the noisy and original speech signals as a training objective.

\begin{table}[!b]
\centering
\caption{Use of DCA and Looping in the five ASR models. The last column lists the blocks that can be repeated in the encoder Looping experiments.}
\label{tab:families}
\small
\setlength{\tabcolsep}{3pt}
\begin{tabular}{@{}lll@{}}
\toprule
Model & Where we use DCA & Blocks\\
\midrule
Whisper & Encoder and decoder attention & 27--32\\
Distil-Whisper & Encoder and decoder attention & 27--32\\
Parakeet & Encoder and convolution & 19--24\\
Qwen3-ASR & Speech encoder and its output & Last 6\\
Cohere & Encoder and decoder attention & 37--48\\
\bottomrule
\end{tabular}
\end{table}

During inference, we combine the shared LoRA updates with their corresponding weight matrices and store the rotation matrices so that we need not compute them for every utterance.
For encoder looping, we use the final speech representation to generate the transcript once. Repeating encoder blocks still requires additional computation. We measure its effect on recognition time in Sec.~\ref{sec:threshold}.

\section{Experiments}
\label{sec:setup}
We describe the models, the data used for training and evaluation, and how we measure accuracy and speed.
\subsection{ASR Models}
We use five pretrained ASR models in our main experiments.
\href{https://huggingface.co/openai/whisper-large-v3-turbo/tree/41f01f3fe87f28c78e2fbf8b568835947dd65ed9}{Whisper-v3-Turbo}~\cite{radford2023whisper} and \href{https://huggingface.co/distil-whisper/distil-large-v3.5/tree/728a7691f3ff1d3d971528d3203a6e9559165d41}{Distil-Whisper-3.5}~\cite{gandhi2023distilwhisper} use a Transformer encoder and decoder.
Parakeet-TDT-0.6B (v3)~\cite{sekoyan2025parakeet} uses a FastConformer encoder~\cite{rekesh2023fastconformer} and a token-and-duration transducer (TDT)~\cite{xu2023tdt}, which predicts a token and how many frames to advance.
Qwen3-ASR-0.6B~\cite{shi2026qwen3} uses the output of a speech encoder as input to a language model.
Cohere-Transcribe-2.0~\cite{cohere2026transcribe} uses a FastConformer encoder and a Transformer decoder.
We evaluate three additional models released by the community in Appendix~\ref{app:community}.

Table~\ref{tab:families} shows how we modify each model.
For models with a separate encoder and decoder, the decoder uses cross-attention to compare the tokens generated so far with the speech features.
We use outputs from different encoder blocks to obtain the keys and values for this operation.
In Parakeet, we also modify the inputs to the convolution and both FFNs of a Conformer block.
For Cohere, we use speech features to weight two prompts that specify whether the model should transcribe disfluencies, such as repetitions.

% Queue the wide tables separately so they do not stack above the results.
\input{tables/table1_main_base_vs_ours.tex}

\subsection{Training and Development Data}
We fine-tune the models on English speech from meetings, earnings calls, audiobooks, talks and conversational recordings.
The training data include AMI, Earnings-22, GigaSpeech, SPGISpeech, LibriSpeech, TED-LIUM and VoxPopuli~\cite{carletta2005ami,delrio2022earnings22,chen2021gigaspeech,oneill2021spgispeech,panayotov2015librispeech,rousseau2012tedlium,wang2021voxpopuli}.
The models use different subsets of these data. We prepared 125,989 utterances (245.46 hours) for Cohere and drew smaller training sets for other models from a pool of 144,000 utterances (317.02 hours).
The training set is disjoint from the development and test sets.
During training, we simulate room reflections, add background noise, reduce the bandwidth of the speech signal and mix speech from different speakers.
To compare checkpoints and study the effect of $\tau$, we built Dev-10 with 5,453 utterances covering the ten test conditions. We used validation data for nine conditions and set aside Indian English recordings from NPTEL and Accented English for Monsoon.

\subsection{Evaluation Datasets}
We use ten public English test sets from the Hugging Face OpenASR benchmark~\cite{openasr2025leaderboard}.
Excluding 90 AMI and 11 GigaSpeech clips with empty transcripts after normalization leaves 76,443 clips (167.24 hours).
We refer to AMI, Earnings-22, GigaSpeech, SPGISpeech, URGENT-24, Monsoon and VoxPopuli as Public-7.
Public-10 also includes URGENT-Clean and the test-clean and test-other subsets of LibriSpeech~\cite{zhang2024urgent,panayotov2015librispeech}.
We use Dev-7 to denote the corresponding seven development sets.

For far-field speech, we use 3,085 single-channel recordings from Treble10-Speech~\cite{treble2025treble10}, which simulates ten rooms.
We add background noise from MUSAN~\cite{snyder2015musan} to each recording at signal-to-noise ratios (SNRs) of 10 and 5\,dB. A lower SNR corresponds to more noise relative to speech.
For LibriSpeech test-other, we evaluate the 2,939 original recordings, the same recordings with MUSAN noise at 5\,dB, and a telephone version sampled at 8\,kHz with $\mu$-law compression.
We also study the effect of reducing the sampling rate to 5\,kHz for five models.
\input{tables/table_robustness.tex}

\subsection{Evaluation Metrics}
We use word error rate (WER) as our evaluation metric~\cite{morris04_interspeech}.
After text normalization, we count the number of substitutions, deletions and insertions required to match the reference transcript.
The WER of a test set is the sum of these counts divided by the number of words in the reference transcripts, expressed as a percentage.
We average the WERs of the individual test sets, giving each test set equal weight.
For Earnings-22, we combine the 341 audio segments into six calls before scoring.

We measure transcription speed using the inverse real-time factor (RTFx)~\cite{srivastav26_interspeech}. We divide the total audio duration on Public-10 by the sum of the batch transcription times on NVIDIA H100 GPUs.
An RTFx of 100 means that the model processes 100 seconds of speech in one second.
For each model, we use the same GPU feature extraction, first-pass decoder and batches of up to 64 recordings for all configurations. We time each batch from the input waveform to the transcript after warmup, excluding data loading and scoring.

\section{Experimental Results}
\label{sec:results}
\subsection{Comparison with the Original ASR Models}
\label{sec:comparison}

\subsubsection*{a) Word error rate}
The three runs per adapted model in Table~\ref{tab:main_results} differ in training settings or the number of passes.
Mean WER decreases for all five models. Whisper shows the largest reduction, from 8.25\% to 5.63\% on Public-7 and from 6.85\% to 4.91\% on Public-10. Cohere has the lowest WER before and after adaptation.

For Qwen3-ASR, mean WER falls from 9.38\% to 8.25\% on AMI but rises from 11.67\% to 11.82\% on URGENT-24.

\subsubsection*{b) Transcription speed}
For timing, we use conditional Looping for Whisper, Distil-Whisper and Parakeet, and one pass for Qwen3-ASR and Cohere. For some models, we used WER and speed on the public test sets to select the number of passes.
The decrease in RTFx ranges from 2.8\% for Qwen3-ASR to 50.6\% for Whisper.

DCA adds computation even on the first pass because it combines features from earlier blocks and neighboring frames. When the model is uncertain, Looping also repeats the last few encoder blocks.
For Whisper, most of the additional time is spent in the first pass. RTFx decreases from 669.0 to 338.2 with one adapted pass and to 330.6 with conditional Looping (Table~\ref{tab:ablation_5row}).
Compared with one adapted pass, conditional Looping reduces RTFx by 2.2\% for Whisper and 20.8\% for Parakeet.

\input{tables/table2_5row_ablation.tex}
\subsection{Effect of Bandwidth and Background Noise}
\label{sec:robustness}
Table~\ref{tab:robustness} compares all eight models on LibriSpeech test-other and Treble10.
On LibriSpeech, adaptation reduces mean WER from 3.55\% to 3.50\% for telephone speech. Further reducing the sampling rate from 8 to 5\,kHz increases WER for all five models tested at both rates.
With added noise at 5\,dB, all eight models improve and mean WER decreases from 7.91\% to 6.94\%.
For Qwen3-ASR, WER increases from 4.63\% to 4.84\% for telephone speech but decreases from 9.78\% to 9.32\% in noise.

On Treble10, adaptation reduces WER for all eight models at both noise levels.
The average reduction is 1.28 percentage points at 10\,dB and 2.72 points at 5\,dB.
For Cohere, WER changes from 1.72\% to 1.73\% without added noise but decreases from 11.44\% to 3.66\% at 5\,dB.

\subsection{Ablation Studies}
\label{sec:ablations}
\subsubsection{Effect of Fine-Tuning, DCA and Looping}
\label{sec:finetuning}
How much does fine-tuning alone help? For Whisper, LoRA alone reduces Public-7 WER from 8.25\% to 5.66\% (Table~\ref{tab:ablation_5row}). With DCA and conditional Looping, WER decreases further to 5.59\%.

\begin{figure*}[b]
\centering
\includegraphics[width=.98\textwidth]{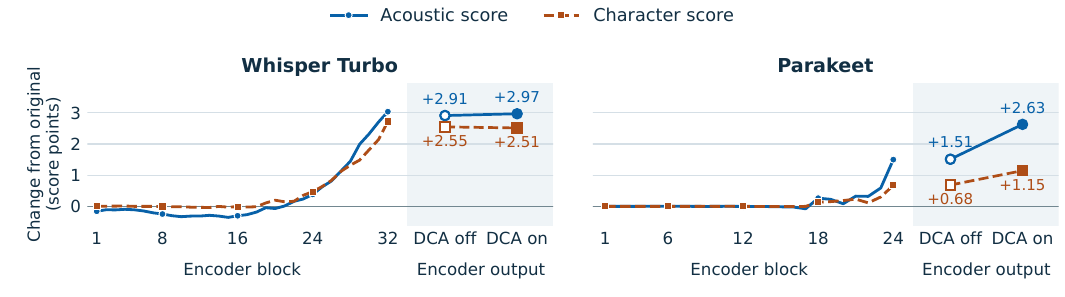}
\caption{Changes from the original model on Treble10 at 5\,dB. The shaded regions compare the same adapted encoder with DCA off and on.}
\label{fig:probe}
\end{figure*}

In the scalar DCA comparison, we assign one weight to each source and repeat the upper blocks without combining their output with the first pass. This gives the lowest Public-7 WER for Distil-Whisper (5.62\%), but increases Parakeet's WER from 6.16\% with LoRA alone to 6.49\%.

With the adapted weights fixed, allowing a second pass changes Public-7 WER by less than 0.01 percentage points for three of the four models in Table~\ref{tab:ablation_5row} before rounding. For Cohere, WER decreases from 4.33\% to 4.30\%, while RTFx decreases from 498.3 to 324.6.

\subsubsection{Predicting Acoustic Features and Characters}
\label{sec:probe}
For Whisper Turbo~\cite{radford2023whisper} and Parakeet~\cite{sekoyan2025parakeet}, we fit a linear predictor at each encoder block and at the output on Treble10 at 5\,dB. We keep the encoders fixed.

Before adding noise, we measure four quantities from the log-Mel spectrogram: the difference in average energy between upper and lower bands, the average absolute change between consecutive frames, the energy in the middle bands relative to the outer bands and the energy above the recording's tenth percentile.
We average each quantity over an encoder frame (20\,ms for Whisper and 80\,ms for Parakeet).

We use \href{https://docs.pytorch.org/audio/stable/generated/torchaudio.pipelines.WAV2VEC2_ASR_BASE_960H.html}{wav2vec~2.0 Base}~\cite{baevski2020wav2vec} to locate each reference letter before adding noise and predict it from the nearest valid frame of the noisy input.

We measure WER on all 3,085 recordings but split them by speaker to evaluate the predictors. We use 1,863 recordings for fitting and 469 to choose the penalty on the squared weights from 0.01, 0.1, 1 and 10.
We refit on both sets. Figures~\ref{fig:first-last} and~\ref{fig:probe} use the remaining 753 recordings from 18 other speakers.
For both tasks, the score is $100(1-E/E_0)$, where $E$ is the sum of squared prediction errors and $E_0$ is the error when we always predict the training mean.
We average the four acoustic scores. For each letter, the target is one for that letter and zero for the other 25. We sum errors over all 26 entries before computing the character score.
A score of zero matches the constant prediction and 100 indicates perfect prediction. Neither score measures transcription accuracy.

Before adaptation, the acoustic score is lower at the last block than at the first, whereas the character score is higher (Fig.~\ref{fig:first-last}).
After adaptation, both scores improve most near the end of each encoder (Fig.~\ref{fig:probe}).
We show the encoder output separately because DCA also combines features across blocks before decoding.
At the output, the acoustic and character scores increase by 2.97 and 2.51 points for Whisper and by 2.63 and 1.15 points for Parakeet, respectively.
All four 95\% confidence intervals lie above zero. We resample the 18 speakers 5,000 times, pairing the original and adapted results for each speaker.

To isolate the effect of DCA at inference, we switch it off and on without changing the adapted weights.
Turning DCA on raises Parakeet's acoustic and character scores by 1.12 and 0.46 points. For Whisper, the changes are $+0.06$ and $-0.04$ points, respectively. The confidence interval for the character score includes zero.

\begin{table}[t]
\centering
\caption{Effect of $\tau$ on Whisper's development set WER (\%) and RTFx with a batch size of 32.}
\label{tab:tau_pareto}
\small
\setlength{\tabcolsep}{4pt}
\begin{tabular}{@{}lrrrr@{}}
\toprule
Method & Repeated (\%) & Dev-7 & Dev-10 & RTFx\\
\midrule
One pass & 0 & 7.017 & 5.718 & 325.3\\
$\tau=0.45$ & 4.2 & 7.020 & 5.720 & 325.3\\
$\tau=0.30$ & 11.8 & 7.009 & 5.712 & 324.2\\
$\tau=0.12$ & 41.5 & 7.004 & 5.713 & 283.8\\
Three decodes & 100 & 7.004 & 5.712 & 88.0\\
\bottomrule
\end{tabular}
\end{table}

\subsubsection{Effect of the Threshold for Looping}
\label{sec:threshold}
For Whisper, we allow up to three encoder passes. Decreasing $\tau$ from 0.30 to 0.12 increases the percentage of utterances processed more than once from 11.8\% to 41.5\% (Table~\ref{tab:tau_pareto}).
Dev-10 WER changes by only 0.001 percentage points, whereas RTFx decreases from 324.2 to 283.8.
At $\tau=0.30$, we obtain the same Dev-10 WER as when we generate a transcript after each of three passes.

For Cohere, the second pass is in the decoder. We generate alternative transcripts when the decoder is uncertain. This reduces WER from 3.66\% to 3.60\% on Treble10 at 5\,dB.

\section{Conclusion}
\label{sec:conclusion}
We proposed DCA and Looping to reuse speech features from earlier blocks and passes.
After adaptation, both acoustic features and transcript characters were easier to predict from the output of Whisper and Parakeet.
On Public-7, the selected configurations reduced WER by 0.14 to 2.66 percentage points for six of the eight models.
On Treble10, all eight models improved at both noise levels, with a larger average reduction in WER at 5\,dB.
To reduce latency, we will test a custom GPU kernel that normalizes, rotates and combines DCA features in one step.
We will explore using DCA in fewer blocks and repeating only the parts of an utterance where the model is uncertain.
Our experiments were limited to English. We also plan to apply DCA and Looping from the start of pretraining on larger multilingual speech datasets.
\section{Generative AI Disclosure and Acknowledgment}
We used generative AI tools to write code and run experiments
(Gemini Carbon) and to draft and edit the manuscript
(GPT-6.3 Astra). We thank the teams behind the eight
open-source ASR models adapted in this work.
\bibliographystyle{IEEEtran}
\bibliography{refs}

\appendices
\setlength{\dbltextfloatsep}{10pt plus 2pt minus 2pt}

\input{tables/table_appendix_noise_floor.tex}
\input{tables/table_community_matched.tex}

\section{Agreement Between ASR Models and Reference Transcripts}
\label{app:floor}
We examine disagreements with the reference transcript to understand how much room remains to reduce WER.
When two models produce the same word and the reference transcript contains a different word, both models can be incorrect. It is also possible that the reference is incorrect~\cite{xiong2017humanparity}.
We examine this issue in a separate evaluation using TheStageAI, Parakeet, Oruk and Cohere.
Let $\bar W$ denote the average WER of these four models with respect to the reference transcript and $\bar D$ the average WER between pairs of models.
Suppose that the models make errors on different words and that none of these errors coincide with errors in the reference.
Under this assumption, the error of each model contributes twice as often to the average pairwise disagreement as to $\bar W$.
We therefore examine the quantity
\begin{equation}
 \widehat\epsilon=\bar W-\bar D/2.
\label{eq:mom_floor}
\end{equation}

We also compute an oracle WER. For each recording, we select the transcript with the fewest errors among the four transcripts using the reference.
Table~\ref{tab:appendix_noise_floor} shows that on Public-7 the estimate in~\eqref{eq:mom_floor} is 3.16\% and the oracle WER is 3.39\%.
The two measures can differ considerably on an individual dataset, e.g., 2.54\% and 4.37\% on Earnings-22.
Models can make the same mistake, particularly for a name or a word obscured by noise. Such errors reduce the disagreement between models without reducing their WER.
Neither measure provides a lower bound on the WER that an ASR model can achieve.

\section{Why Are Some Public-7 Gains Small?}
\label{app:community}
Table~\ref{tab:community_matched} compares the original models with one-pass DCA and conditional Looping for the three additional models. We use conditional Looping for all three in Table~\ref{tab:robustness}.
Musci, TheStageAI and Oruk have already been fine-tuned for ASR, which may limit the benefit of further adaptation.
In separate fine-tuning experiments without DCA or Looping, their Public-7 WERs were 4.95\%, 4.98\% and 4.97\%, respectively.
We call DCA \emph{sparse} when used in selected blocks and \emph{dense} when used in every encoder block except the first.

\subsection{Musci-Qwen-2B}
We obtain a WER of 5.03\% with DCA in 6 of 24 blocks and 4.97\% with DCA in 23 blocks.
We also change the training procedure: we keep the language model fixed and use token probabilities from the original speech as targets for noisy speech.
Thus, we cannot attribute this difference to the number of blocks alone.

\subsection{TheStageAI and Oruk-Fourier-2B}
For TheStageAI's Whisper-Turbo, we use DCA in 31 of 32 encoder blocks and in all four decoder cross-attention layers. We also change how we tokenize leading spaces and remove repeated sequences at the end of the transcript.
WER decreases from 3.32\% to 3.14\% on Monsoon but increases from 6.99\% to 7.08\% on AMI.

For Oruk, we use sparse DCA and repeat part of the language model rather than the speech encoder for uncertain utterances.

\subsection{Effect of the Recording Conditions}
On Treble10 at 5\,dB, WER decreases by 0.57, 0.41 and 0.78 percentage points for Musci, TheStageAI and Oruk, respectively.
Without added noise, WER decreases by 0.14 points for Musci and 0.03 for Oruk, and increases by 0.04 for TheStageAI.
These results suggest better recognition in noise. Without a fine-tuning-only comparison on Treble10 for these models, we cannot separate the effect of DCA and Looping from that of training on noisy speech.

\end{document}

%% file: tables/table1_main_base_vs_ours.tex
\begin{table*}[b]
\centering
\caption{OpenASR WER (\%). We report the mean $\pm$ sample standard deviation over three adapted runs.}
\label{tab:main_results}
\small
\setlength{\tabcolsep}{2pt}
\renewcommand{\arraystretch}{1.08}
\begin{tabular*}{\textwidth}{@{\extracolsep{\fill}}l*{5}{rr}@{}}
\toprule
Test set & \multicolumn{2}{c}{\textbf{Whisper Turbo}} & \multicolumn{2}{c}{\textbf{Distil-Whisper}} & \multicolumn{2}{c}{\textbf{Parakeet}} & \multicolumn{2}{c}{\textbf{Qwen3-ASR}} & \multicolumn{2}{c}{\textbf{Cohere}} \\
\cmidrule(lr){2-3}\cmidrule(lr){4-5}\cmidrule(lr){6-7}\cmidrule(lr){8-9}\cmidrule(lr){10-11}
 & Base & Adapted & Base & Adapted & Base & Adapted & Base & Adapted & Base & Adapted \\
\midrule
AMI & 13.62 & \textbf{7.72}{\footnotesize$\,\pm\,$0.08} & 12.26 & \textbf{7.86}{\footnotesize$\,\pm\,$0.15} & 10.06 & \textbf{8.91}{\footnotesize$\,\pm\,$0.13} & 9.38 & \textbf{8.25}{\footnotesize$\,\pm\,$0.26} & 6.52 & \textbf{6.41}{\footnotesize$\,\pm\,$0.00} \\
Earnings-22 & 7.89 & \textbf{5.55}{\footnotesize$\,\pm\,$0.12} & 7.77 & \textbf{5.70}{\footnotesize$\,\pm\,$0.15} & 6.31 & 6.47{\footnotesize$\,\pm\,$0.37} & 7.87 & \textbf{7.29}{\footnotesize$\,\pm\,$0.08} & 4.68 & \textbf{4.46}{\footnotesize$\,\pm\,$0.15} \\
GigaSpeech & 8.46 & \textbf{7.17}{\footnotesize$\,\pm\,$0.03} & 8.24 & \textbf{7.44}{\footnotesize$\,\pm\,$0.06} & 8.28 & \textbf{7.83}{\footnotesize$\,\pm\,$0.04} & 7.63 & \textbf{7.58}{\footnotesize$\,\pm\,$0.04} & 7.12 & \textbf{7.07}{\footnotesize$\,\pm\,$0.03} \\
SPGISpeech & 2.68 & \textbf{1.94}{\footnotesize$\,\pm\,$0.01} & 2.57 & \textbf{2.08}{\footnotesize$\,\pm\,$0.08} & 3.19 & \textbf{2.71}{\footnotesize$\,\pm\,$0.07} & 2.74 & \textbf{2.44}{\footnotesize$\,\pm\,$0.18} & 2.97 & \textbf{1.78}{\footnotesize$\,\pm\,$0.06} \\
URGENT-24 & 13.74 & \textbf{11.64}{\footnotesize$\,\pm\,$0.40} & 12.36 & \textbf{11.89}{\footnotesize$\,\pm\,$0.09} & 11.64 & \textbf{10.55}{\footnotesize$\,\pm\,$0.05} & 11.67 & 11.82{\footnotesize$\,\pm\,$0.44} & 6.83 & \textbf{6.54}{\footnotesize$\,\pm\,$0.06} \\
Monsoon (EN-IN) & 4.78 & \textbf{3.37}{\footnotesize$\,\pm\,$0.04} & 3.65 & \textbf{3.30}{\footnotesize$\,\pm\,$0.04} & 4.24 & \textbf{3.78}{\footnotesize$\,\pm\,$0.03} & 4.27 & 4.29{\footnotesize$\,\pm\,$0.21} & 2.73 & 2.75{\footnotesize$\,\pm\,$0.07} \\
VoxPopuli & 6.59 & \textbf{2.01}{\footnotesize$\,\pm\,$0.18} & 2.23 & \textbf{1.88}{\footnotesize$\,\pm\,$0.04} & 3.20 & \textbf{2.22}{\footnotesize$\,\pm\,$0.11} & 2.97 & 3.31{\footnotesize$\,\pm\,$0.72} & 1.30 & 1.54{\footnotesize$\,\pm\,$0.17} \\
\midrule
\textbf{Public-7 average} & 8.25 & \textbf{5.63}{\footnotesize$\,\pm\,$0.08} & 7.01 & \textbf{5.74}{\footnotesize$\,\pm\,$0.05} & 6.70 & \textbf{6.07}{\footnotesize$\,\pm\,$0.04} & 6.65 & \textbf{6.43}{\footnotesize$\,\pm\,$0.05} & 4.59 & \textbf{4.36}{\footnotesize$\,\pm\,$0.05} \\
\midrule
URGENT-Clean & 5.78 & \textbf{4.66}{\footnotesize$\,\pm\,$0.13} & 5.40 & \textbf{4.91}{\footnotesize$\,\pm\,$0.01} & 5.66 & \textbf{4.79}{\footnotesize$\,\pm\,$0.11} & 5.10 & 5.21{\footnotesize$\,\pm\,$0.14} & 3.85 & 3.86{\footnotesize$\,\pm\,$0.06} \\
LibriSpeech Clean & 1.62 & \textbf{1.51}{\footnotesize$\,\pm\,$0.04} & 1.86 & \textbf{1.80}{\footnotesize$\,\pm\,$0.02} & 1.60 & \textbf{1.55}{\footnotesize$\,\pm\,$0.03} & 1.69 & 1.69{\footnotesize$\,\pm\,$0.04} & 1.03 & \textbf{1.00}{\footnotesize$\,\pm\,$0.01} \\
LibriSpeech Other & 3.39 & 3.53{\footnotesize$\,\pm\,$0.11} & 4.44 & \textbf{4.19}{\footnotesize$\,\pm\,$0.01} & 3.18 & \textbf{3.16}{\footnotesize$\,\pm\,$0.01} & 3.99 & \textbf{3.93}{\footnotesize$\,\pm\,$0.22} & 2.14 & \textbf{2.10}{\footnotesize$\,\pm\,$0.04} \\
\midrule
\textbf{Public-10 average} & 6.85 & \textbf{4.91}{\footnotesize$\,\pm\,$0.07} & 6.08 & \textbf{5.11}{\footnotesize$\,\pm\,$0.04} & 5.74 & \textbf{5.20}{\footnotesize$\,\pm\,$0.02} & 5.73 & \textbf{5.58}{\footnotesize$\,\pm\,$0.01} & 3.92 & \textbf{3.75}{\footnotesize$\,\pm\,$0.03} \\
\midrule
\multicolumn{11}{l}{\textit{Selected configurations (WER and speed from the same run)}} \\
Public-7 WER & 8.25 & \textbf{5.59} & 7.01 & \textbf{5.70} & 6.70 & \textbf{6.02} & 6.65 & \textbf{6.35} & 4.59 & \textbf{4.33} \\
Public-10 WER & 6.85 & \textbf{4.85} & 6.08 & \textbf{5.08} & 5.74 & \textbf{5.17} & 5.73 & \textbf{5.58} & 3.92 & \textbf{3.72} \\
Public-10 RTFx & 669.0 & 330.6 & 718.9 & 367.9 & 4523.8 & 2964.7 & 661.2 & 642.9 & 937.5 & 498.3 \\
\bottomrule
\end{tabular*}
\end{table*}

%% file: tables/table_robustness.tex
\begin{table*}[t]
\centering
\caption{WER (\%) before and after adaptation on LibriSpeech test-other and Treble10.}
\label{tab:robustness}
\setlength{\tabcolsep}{3pt}
\renewcommand{\arraystretch}{1.1}
\resizebox{.99\textwidth}{!}{%
\begin{tabular}{@{}l*{12}{r}@{}}
\toprule
 & \multicolumn{6}{c}{\textbf{LibriSpeech test-other}} & \multicolumn{6}{c}{\textbf{Treble10}} \\
\cmidrule(lr){2-7}\cmidrule(lr){8-13}
 & \multicolumn{2}{c}{Original audio} & \multicolumn{2}{c}{Telephone (8 kHz)} & \multicolumn{2}{c}{Noise (5 dB)} & \multicolumn{2}{c}{Original audio} & \multicolumn{2}{c}{Noise (10 dB)} & \multicolumn{2}{c}{Noise (5 dB)} \\
\cmidrule(lr){2-3}\cmidrule(lr){4-5}\cmidrule(lr){6-7}\cmidrule(lr){8-9}\cmidrule(lr){10-11}\cmidrule(lr){12-13}
Model & Base & Adapted & Base & Adapted & Base & Adapted & Base & Adapted & Base & Adapted & Base & Adapted \\
\midrule
Whisper Turbo & 3.39 & 3.40 & 4.03 & \textbf{3.99} & 7.95 & \textbf{7.13} & 4.17 & \textbf{4.03} & 9.06 & \textbf{7.78} & 16.22 & \textbf{12.57} \\
Distil-Whisper & 4.44 & \textbf{4.19} & 5.07 & \textbf{4.74} & 9.39 & \textbf{8.15} & 4.93 & \textbf{4.62} & 10.34 & \textbf{8.04} & 18.28 & \textbf{12.47} \\
Parakeet & 3.18 & \textbf{3.15} & 3.70 & \textbf{3.63} & 12.81 & \textbf{10.11} & 3.22 & \textbf{3.13} & 11.36 & \textbf{8.34} & 19.45 & \textbf{17.41} \\
Qwen3-ASR & 3.99 & 4.19 & 4.63 & 4.84 & 9.78 & \textbf{9.32} & 4.24 & 4.32 & 9.80 & \textbf{8.92} & 18.38 & \textbf{17.63} \\
Cohere & 2.14 & \textbf{2.08} & 2.26 & \textbf{2.20} & 4.65 & \textbf{3.21} & 1.72 & 1.73 & 4.23 & \textbf{2.35} & 11.44 & \textbf{3.66} \\
Musci & 2.20 & \textbf{2.11} & 2.69 & \textbf{2.50} & 5.93 & \textbf{5.75} & 2.64 & \textbf{2.50} & 6.03 & \textbf{5.77} & 13.07 & \textbf{12.50} \\
TheStageAI & 3.17 & \textbf{3.14} & 3.45 & 3.50 & 6.39 & \textbf{6.04} & 3.16 & 3.20 & 5.20 & \textbf{5.05} & 9.49 & \textbf{9.08} \\
Oruk & 2.18 & \textbf{2.14} & 2.58 & 2.60 & 6.39 & \textbf{5.80} & 2.45 & \textbf{2.42} & 6.01 & \textbf{5.55} & 13.87 & \textbf{13.10} \\
\bottomrule
\end{tabular}}
\end{table*}

%% file: tables/table2_5row_ablation.tex
\begin{table*}[t]
\centering
\caption{Effect of fine-tuning, DCA and Looping. WER (\%) on Public-7 and Treble10 at 5\,dB, and RTFx on Public-10.}
\label{tab:ablation_5row}
\small
\renewcommand{\arraystretch}{1.36}
\begin{tabular*}{\textwidth}{@{\extracolsep{\fill}}llrrrrr@{}}
\toprule
Model & Metric & Original & \shortstack{LoRA\\only} & \shortstack{Scalar DCA\\+ Looping} & \shortstack{DCA,\\one pass} & \shortstack{DCA + conditional\\Looping} \\
\midrule
 & Public-7 WER $\downarrow$ & 8.25 & 5.66 & 5.62 & \textbf{5.59} & \textbf{5.59} \\
\textbf{Whisper Turbo} & Treble10 WER $\downarrow$ & 16.22 & 13.64 & 13.49 & \textbf{12.57} & \textbf{12.57} \\
 & Public-10 RTFx $\uparrow$ & \textbf{669.0} & 668.0 & 379.6 & 338.2 & 330.6 \\
\midrule
 & Public-7 WER $\downarrow$ & 7.01 & 5.82 & \textbf{5.62} & 5.70 & 5.70 \\
\textbf{Distil-Whisper} & Treble10 WER $\downarrow$ & 18.28 & 13.99 & \textbf{12.34} & 12.47 & 12.47 \\
 & Public-10 RTFx $\uparrow$ & \textbf{718.9} & 718.1 & 409.9 & 377.0 & 367.9 \\
\midrule
 & Public-7 WER $\downarrow$ & 6.70 & 6.16 & 6.49 & 6.03 & \textbf{6.02} \\
\textbf{Parakeet} & Treble10 WER $\downarrow$ & 19.45 & 17.50 & \textbf{17.32} & 17.44 & 17.41 \\
 & Public-10 RTFx $\uparrow$ & \textbf{4523.8} & 4518.9 & 3674.2 & 3743.0 & 2964.7 \\
\midrule
 & Public-7 WER $\downarrow$ & 4.59 & 4.43 & 4.49 & 4.33 & \textbf{4.30} \\
\textbf{Cohere} & Treble10 WER $\downarrow$ & 11.44 & 4.00 & 3.64 & 3.66 & \textbf{3.60} \\
 & Public-10 RTFx $\uparrow$ & 937.5 & \textbf{953.7} & 767.9 & 498.3 & 324.6 \\
\bottomrule
\end{tabular*}
\end{table*}

%% file: tables/table_appendix_noise_floor.tex
\begin{table*}[t]
\centering
\caption{Agreement among four ASR models. $\bar W$ is their mean WER, $\bar D$ is their mean pairwise disagreement, and $\widehat\epsilon$ is defined in~\eqref{eq:mom_floor}. We give the number of recordings after grouping Earnings-22 segments by call. All error rates are in percent.}
\label{tab:appendix_noise_floor}
\renewcommand{\arraystretch}{1.0}
\normalsize
\begin{tabular*}{\textwidth}{@{\extracolsep{\fill}}lrrrrrr@{}}
\toprule
Test set & Recordings & Reference words & $\bar W$ & $\bar D$ & Oracle WER & $\widehat\epsilon$\\
\midrule
AMI Meeting & 7,715 & 82,348 & 7.23 & 5.15 & 4.43 & 4.65 \\
Earnings-22 & 6 & 15,396 & 5.38 & 5.69 & 4.37 & 2.54 \\
GigaSpeech & 18,757 & 397,143 & 7.19 & 2.40 & 5.87 & 5.99 \\
SPGISpeech & 39,341 & 968,595 & 2.01 & 1.35 & 1.19 & 1.34 \\
URGENT-24 & 1,000 & 18,545 & 8.78 & 8.23 & 5.20 & 4.66 \\
Monsoon (EN-IN) & 2,102 & 48,869 & 3.31 & 2.43 & 1.98 & 2.09 \\
VoxPopuli & 628 & 17,781 & 1.72 & 1.72 & 0.67 & 0.86 \\
\midrule
URGENT-Clean & 1,000 & 18,545 & 4.34 & 2.86 & 2.91 & 2.91 \\
LS-Clean & 2,620 & 53,000 & 1.25 & 0.94 & 0.69 & 0.77 \\
LS-Other & 2,939 & 52,841 & 2.64 & 2.20 & 1.39 & 1.54 \\
\midrule
Public-7 & 69,549 & 1,548,677 & 5.09 & 3.85 & 3.39 & 3.16 \\
Public-10 & 76,108 & 1,673,063 & 4.38 & 3.30 & 2.87 & 2.74 \\
\bottomrule
\end{tabular*}
\end{table*}

%% file: tables/table_community_matched.tex
\begin{table*}[!b]
\centering
\caption{Additional models. WER (\%) on Public-7 and Treble10 at 5\,dB, and RTFx on Public-10.}
\label{tab:community_matched}
\small
\renewcommand{\arraystretch}{1.04}
\begin{tabular*}{\textwidth}{@{\extracolsep{\fill}}llrrr@{}}
\toprule
Model & Metric & Original & \shortstack{DCA,\\one pass} & \shortstack{DCA + conditional\\Looping} \\
\midrule
 & Public-7 WER $\downarrow$ & 5.11 & \textbf{4.97} & \textbf{4.97} \\
\textbf{Musci} & Treble10 WER $\downarrow$ & 13.07 & \textbf{12.45} & 12.50 \\
 & Public-10 RTFx $\uparrow$ & \textbf{642.4} & 592.4 & 564.8 \\
\midrule
 & Public-7 WER $\downarrow$ & 5.00 & \textbf{4.97} & \textbf{4.97} \\
\textbf{TheStageAI} & Treble10 WER $\downarrow$ & 9.49 & \textbf{9.00} & 9.08 \\
 & Public-10 RTFx $\uparrow$ & \textbf{666.8} & 195.4 & 152.4 \\
\midrule
 & Public-7 WER $\downarrow$ & 5.01 & \textbf{4.99} & \textbf{4.99} \\
\textbf{Oruk} & Treble10 WER $\downarrow$ & 13.87 & 13.13 & \textbf{13.10} \\
 & Public-10 RTFx $\uparrow$ & \textbf{554.6} & 435.6 & 395.6 \\
\bottomrule
\end{tabular*}
\end{table*}